# Transmission Characteristics of Air-Clad Polypropylene Terahertz Waveguides under Localized Heating

**Wenbo Liu[1], Boquan Xu[1], Bailiang Liu[1,2], Peian Li[3], Xiaoxiang Li[1], Kefeng Huang[1], Yasith Amarasinghe[4], Chenxi Wang[5], and Jianjun Ma[1,2,*]**

[1] *School of Integrated Circuits and Electronics, Beijing Institute of Technology, Beijing, China 100081*
[2] *Tangshan Research Institute, Beijing Institute of Technology, Tangshan, Hebei, China 063000*
[3] *School of Information Communication Engineering, Beijing Information Science and Technology University, Beijing, China 102206*
[4] *Physics Department, Philipps University of Marburg, Germany 35037*
[5] *Beijing Radio Metrology Testing Institute, Beijing, China 100039*

**Abstract:** Polymer dielectric waveguides are promising flexible terahertz interconnects for compact equipment, but they may pass close to heat-dissipating electronic components. How the resulting localized heating affects their transmission is not well understood. We heat a section of 3D-printed, air-clad polypropylene waveguides between two heating plates and measure the continuous-wave transmission at 110-320 GHz. We analyze the results with thermomechanical, modal, and coupled-mode calculations and derive a closed-form expression for the thermal phase shift of a guided mode. The received-power response is governed mainly by thermally induced phase shifts, not attenuation. Interference at the receiver converts these shifts into power changes whose sign depends on the interference state before heating. In a single-waveguide test, the error vector magnitude of a 1-GBd quadrature phase-shift keying signal did not increase during heating. These results guide the design of thermally stable interconnects and suggest phase-based temperature sensing.

## 1. Introduction

Growing data rates and integration densities demand short-reach board-to-board and module-to-module interconnects that combine bandwidth, compactness, and routing flexibility. This demand has driven the development of terahertz (THz) interconnect technologies [1,2]. Free-space THz links achieve high data rates but remain sensitive to misalignment and line-of-sight blockage [3,4]. Metallic transmission lines suffer from conductor loss, dielectric loss, and substrate leakage [5] and require impedance-matched transitions [6,7]. Polymer dielectric waveguides combine low-loss transmission with routing flexibility [2,8]. Their cross sections can be tailored to control modal confinement [9,10]. Additive manufacturing allows waveguides, bends, and couplers to be printed as air-suspended circuits and integrated in three dimensions [8,11]. Inside equipment, however, such waveguides may pass close to localized heat sources. The resulting temperature rises are spatially nonuniform [12] and evolve with the dissipated power and cooling conditions [13]. Their transmission stability must therefore be assessed under localized heating and subsequent cooling, not only at room temperature.

Table I summarizes some representative studies. Variable-temperature THz spectroscopy has linked the refractive index and absorption of polymers to molecular motion and morphology [14]. Thermo-optic coefficients have been measured for polymers including polypropylene (PP) over 0.2-1.8 THz and 298-373 K [15]. For some polymers and blends heating decreases the refractive index while changing the absorption comparatively little [16]. Characterization over broad temperature ranges [17,18] and studies of phase transitions and thermal aging [19–23] have related these properties to structural state and thermal history. At the waveguide level, thermal effects have been evaluated mainly through transmission loss. Examples include temperature-dependent material absorption in polymer fibers [24] and the loss reduction of printed PP fibers by annealing [25]. Metal-PP composite hollow waveguides have been tested under high- and low-temperature operation [26], damp heat, and temperature cycling [27]. In these studies, heating is uniform or environmental, and the thermal response is interpreted through changes in attenuation.

**Table I. Representative Studies on Terahertz Interconnects, Thermal Effects, and Coherent Effects in Waveguides**

| Topic | Refs. | Typical Scope | Contributions |
| --- | --- | --- | --- |
| THz links, waveguides, and measurement fixtures | [1–11,28–33] | Free-space links, interconnect losses, printed guides, couplers, low-permittivity supports | Identify constraints on THz links; demonstrate routing, coupling, and measurement |
| Nonuniform thermal environments | [12,13] | Local heat sources, heat spreading, cooling transients | Relate dissipation and cooling to spatial and temporal temperature variations |
| Electromagnetic properties of polymers | [14–18,34–36] | Dielectric spectra, refractive index, absorption, thermo-optic models | Characterize polymer properties and their temperature dependence |
| Polymer structure and thermal history | [19–23] | Glass transition, crystalline order, phase transitions, thermal aging | Relate structural changes and aging to the THz response |
| Waveguide thermal response and reliability | [24–27] | Heating of polymer fibers, annealing of printed fibers, environmental tests of coated hollow guides | Report attenuation changes under uniform or environmental heating; phase effects not addressed |
| Coherent and phase effects in guided waves | [30,37–40] | Thermal phase sensitivity of fibers, modal noise, roughness-induced mode conversion, multimode interference | Establish phase sensitivity and intermodal interference; not applied to heated THz polymer links |

A temperature change, however, also alters the accumulated propagation phase, whereas the bulk absorption coefficient of PP increases by less than 10% between 25 and 57 $^{o}$C [15,35]. In optical fibers, thermal phase sensitivity underlies interferometric temperature sensing [37]. In multimode fibers driven by coherent sources, perturbation-induced changes of the intermodal phases, combined with mode-selective loss, produce received-power fluctuations known as modal noise [38,39]. THz dielectric waveguide links share the ingredients of these effects - coherent continuous-wave (CW) sources, guides that become multimode as the frequency increases, and radiation that bypasses the guide. Yet their response to localized heating has not been analyzed from this coherent perspective.

To address this gap, we try to investigate the received-power response of air-clad PP waveguides fabricated by fused deposition modeling (FDM) to localized heating and subsequent cooling. Only one section of the waveguide is heated, so that, unlike in previous studies, the temperature varies strongly along the waveguide. CW measurements on several cross-sectional sizes are combined with thermomechanical simulations, modal analysis, and coupled-mode calculations. Together they show how thermally induced changes in material properties and the geometry affect attenuation and phase accumulation. We also measure the error vector magnitude (EVM) of a 1-GBd quadrature phase-shift keying (QPSK) signal transmitted through one of the waveguides.

## 2. Experimental Methods

Figures 1(a) and (b) show the experimental arrangement and the waveguide layout, respectively. PP was selected as the core material because of its low dielectric loss at THz frequencies and its compatibility with FDM printing [28]. Its reported refractive index is approximately 1.50-1.51 over 100-500 GHz [35,41]. Each waveguide was printed flat on the build plate as a single piece from Ultimaker PP filament with an Ultimaker 2+ Connect printer (0.4-mm nozzle, 220 $^{o}$C, 100-μm layers, 100% concentric infill). The deposited lines therefore ran along the propagation direction. Square cross sections with nominal side lengths of 0.6, 0.8, 1.0, and 1.2 mm were fabricated with the same printing parameters, with three independently printed samples per size.

The mean width and the mean height of each waveguide, measured with a vernier caliper at six locations along the straight sections, were within 100 μm of the nominal side length. All calculations use the nominal dimensions, and the sensitivity of the mode-family classification to the side length is quantified later. All samples had the same U-shaped layout as shown in Fig. 1(b): two 130-mm horizontal straight sections and a 160-mm central straight section connected by two 90o circular bends. The centerline bend radius was 20 mm, as in previous dielectric-waveguide studies [30,31,42,43], and the total centerline length was approximately 483 mm. The plane of the layout was vertical. The transmitting and receiving horns were parallel and approximately 200 mm apart, so that neither lay in the main beam of the other.

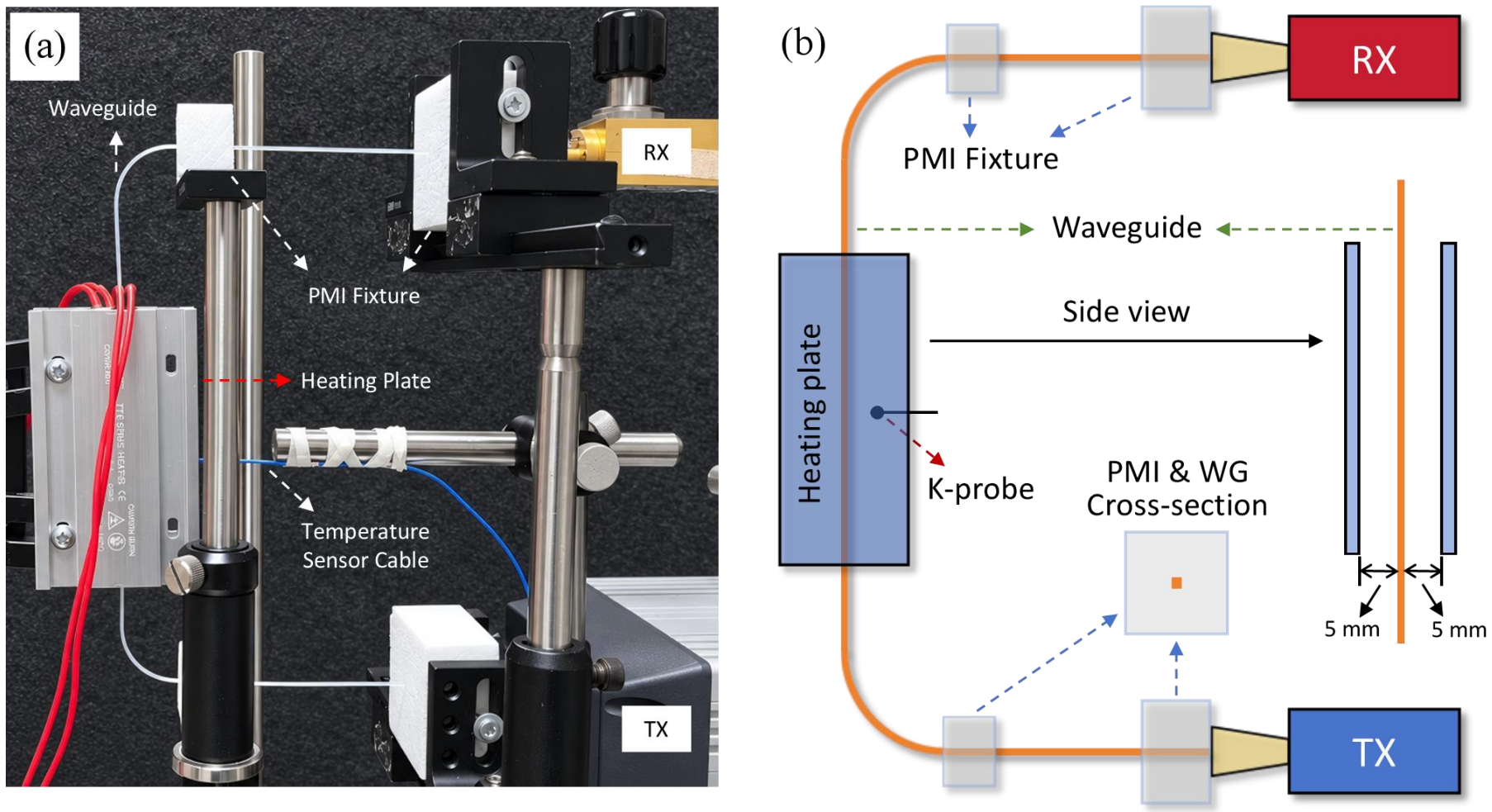

Fig. 1. Experimental setup for measuring the received-power response of air-clad PP waveguides under localized heating. (a) Photograph of the setup. (b) Schematic of the U-shaped waveguide and heating arrangement. Side view: 5-mm gap between the waveguide axis and each heating plate. Cross-sectional view: waveguide held in a polymethacrylimide (PMI) foam support. TX: transmitter; RX: receiver.

The received-power response was measured with the unmodulated CW. A Ceyear 1465D signal generator (output power 0 dBm) drove a frequency multiplier module, which fed the waveguide through a transmitting horn. A receiving horn of the same model directed the waveguide output to a power sensor read by a Ceyear 2438-series power meter. The 110-170 GHz configuration used a Ceyear 82406B multiplier, pyramidal horns (HD-1400SGAH25; aperture 18.37 mm×12.34 mm), and a Ceyear 71718 power sensor. The 220-320 GHz configuration used a Ceyear 82406D multiplier, conical horns (Ceyear 89901S; aperture diameter 6.82 mm), and a Ceyear 87106B power sensor. All horns had a nominal gain of 25 dB and were linearly polarized perpendicular to the plane of the U-shaped waveguide. The power meter averaged 128 samples per reading, and the readings were recorded at approximately 5 Hz. The frequency steps were 10 and 20 GHz in the lower and upper bands, respectively. The noise floor of the system is approximately -40 dBm.

Each end of the waveguide was held at the center of the corresponding horn aperture, with its end face approximately in the plane of the horn mouth. Similar end-face coupling was used in previous transmission measurements of THz polymer waveguides [30,31]. Because the apertures are much larger than the waveguide cross sections, only part of the transmitted power is launched into the guided modes, and the remainder is radiated near the input. The coupling efficiency was not measured, because the analysis below uses only the change in received power within each record, with the coupling arrangement unchanged. The waveguide rested on four polymethacrylimide (PMI) foam blocks, a low-permittivity, low-loss support material [32].

The blocks covered approximately 30 mm adjacent to each horn aperture and 20 mm adjacent to each bend, leaving the intervening 80 mm of each horizontal section exposed to air.

Localized heating was applied by two aluminum-alloy positive-temperature-coefficient heating plates (100 mm × 60 mm × 8 mm in L×W×H, rated power 17 W, maximum surface temperature approximately 72 $^{o}C$) mounted on movable guide rails. In the heating position, the plates faced each other on opposite sides of the plane of the U-shaped waveguide. They were separated by approximately 10 mm, so that the waveguide axis was approximately 5 mm from each plate. The plates were centered along the central straight section, with their 100-mm-long sides aligned with the waveguide axis. The noncontact heating region thus extended approximately 100 mm and ended approximately 30 mm from each straight-to-bend junction. A K-type thermocouple (reading resolution of 0.1 $^{o}C$) monitored the local air temperature in the midplane between the two plates at the axial midpoint of the heated section. It was offset laterally by approximately 5 mm from the waveguide axis.

Each record began at room temperature and covered one heating-cooling cycle. The preheated, energized plates were moved into position within approximately 5-6 s and remained there for 180-190 s. They were then retracted to at least 50 cm from the waveguide, which cooled naturally for 300-310 s. The instants at which the plates reached and left the heating position were identified, to within approximately ±1 s, from the brief power transients that accompany the plate motion. Air conditioning maintained the laboratory temperature at approximately 25 $^{o}C$, within approximately ±0.2 $^{o}C$ during each measurement. The thermocouple reading was noted before each measurement and at its maximum during heating (approximately 57-58 $^{o}C$). One cycle was recorded for each sample-frequency combination, with a fresh reference recorded immediately before it. Within each frequency band, the measurements proceeded in ascending frequency order with the waveguide, the supports, and the coupling positions fixed. Over the first 5 s, the standard deviation of the received power did not exceed 0.04 dB in any record. By the end of the cooling period, the received power had returned to within approximately ±0.1 dB of the reference in most records. Source and sensor drift was therefore small compared with the larger responses analyzed below. Residual offsets of several tenths of a decibel in some records may reflect incomplete thermal recovery.

## 3. Results and Discussion

### *3.1 Modal and Thermal Baseline*

We computed the guided modes of the air-clad square PP waveguides at 25 $^{o}C$ and at the measurement frequencies with a full-vector finite-difference method [44] (numerical details in Section S1 of Supplement 1). Guided members were identified as modal solutions whose effective index satisfies $1<n_{\mathrm{eff}}<n_{\mathrm{PP}}$, where $n_{\mathrm{PP}}$ is the PP refractive. Polarization-resolved members that share a transverse field pattern form a spatial mode family. The fundamental family, for example, consists of the $x$- and $y$-polarized members $\mathrm{E}_{11}^{x}$ and $\mathrm{E}_{11}^{y}$.

Because of the square symmetry and the large index contrast, the second-order members are hybrid combinations of the $\mathrm{E}_{12}$- and $\mathrm{E}_{21}$-type patterns. We retain the conventional labels, which identify the dominant field pattern (see Fig. S1 in Supplementary). The core power fraction of member $m$, the fraction of its axial power carried in the PP core [33], is

$$\Gamma_{p,m} = \frac{\int_{A_{pp}} S_m \cdot \hat{s} dA}{\int_{A_{all}} S_m \cdot \hat{s} dA}, S_m = \frac{1}{2} \mathrm{Re}\left( E_m \times H_m^* \right) \tag{1}$$

where $A_{pp}$ is the PP core region, $A_{all}$ is the full cross-sectional integration domain, and $\hat{s}$ is the unit normal to the cross section in the forward propagation direction. The complex field phasors of member $m$ are $E_m$ and $H_m$ (the asterisk denotes complex conjugation), and $S_m$ is the time-averaged Poynting vector. We use $\Gamma_{p,m}=0.5$ as a descriptive threshold between core-dominant members ($\Gamma_{p,m}>0.5$) and air-dominant members ($\Gamma_{p,m}<0.5$).

Figure 2(a) summarizes the number of spatial mode families supported by each waveguide size. In the 110-170 GHz band, all waveguides support one family, except the 1.2-mm waveguide at 160 and 170 GHz, which supports two. In the 220-320 GHz band, the family counts increase from 1, 1, 3, and 3 at 220 GHz to 2, 3, 5, and 7 at 320 GHz, in ascending order of side length. A separate eigenmode sweep in 1-GHz steps locates the onset of the second family, where the largest effective index outside the fundamental pair crosses the light line of air ($n_{\mathrm{eff}} = 1$). The onset lies at 151-152, 230-231, and 305-306 GHz for nominal side lengths of 1.2, 0.8, and 0.6 mm, respectively (see Fig. S2 in the Supplementary). The product of onset frequency and side length is therefore nearly constant (approximately 183 GHz·mm), which places the onset of the 1.0-mm waveguide between the two measurement bands. A deviation $\Delta a$ of the side length a shifts the onset frequency fc by approximately $-f_{\mathrm{c}}\Delta a/a$. Ten of the 43 size-frequency combinations analyzed below therefore change between the single- and multiple-family classes for a deviation of approximately 100 μm or less, the tolerance of the present dimensional measurement. Two of them (1.2 mm at 150 GHz and 0.6 mm at 300 GHz, both nominally single-family) do so for less than 20 μm (see Section S1 in the Supplementary). The classification of these combinations therefore rests on the nominal dimensions. Figure 2(b) shows the core power fraction of the fundamental mode, which increases with frequency and with side length. At 220 GHz, it increases from 0.494 for the 0.6-mm waveguide to 0.922 for the 1.2-mm waveguide.

Heating changes the refractive index of PP [15], and thermal expansion changes the cross section and the propagation path. We computed the temperature and deformation fields of all four sizes with coupled heat-transfer and solid-mechanics finite-element analyses in COMSOL Multiphysics (Section S2 and Table S1). The temperature rise and deformation are concentrated in the central straight section and the adjacent bends (Fig. 2(c)). The upper bend is warmer than the lower one, consistent with buoyancy-driven convection of the heated air. After 180 s of heating, the simulated peak temperature of the 1.0-mm waveguide is approximately 57.2 $^{\mathrm{o}}$C. The centerline has moved by up to 1.275 mm, predominantly outward in the plane of the U. The arms are held at fixed heights, so the elongation of the vertical section is accommodated by bowing. The width and height changes, $\Delta w$ and $\Delta h$, nearly coincide (Fig. 2(d)), with maximum increases of 2.54 to 5.08 μm for side lengths of 0.6 to 1.2 mm. The total centerline arc length increases by approximately 0.535-0.540 mm (Fig. S3). With the mean linear thermal expansion coefficient of the model, $\alpha_{\mathrm{T}} = 1.30 \times 10^{-4}\ \mathrm{K}^{-1}$ (Table S1), these values correspond to an effective heated length, $L_{\mathrm{h}} = \int \Delta T \mathrm{d}\ell / \Delta T_{\mathrm{max}} \approx 128$ mm. Here $\Delta T$ is the local temperature rise along the centerline arc length $\ell$, and $\Delta T_{\mathrm{max}}$ is its maximum. This length exceeds the 100-mm plate length because the heated air also warms the adjacent parts of the waveguide.

The propagation analysis also requires the dielectric properties of PP over 25-58 $^{\mathrm{o}}$C. These were not measured for the printed PP, so we combined a room-temperature measurement with literature data. THz time-domain spectroscopy (T-SPEC 800) was performed on a 2-mm-thick PP plate printed with the same material and printing parameters as the waveguides. It yielded a refractive index between 1.478 and 1.498 over the two measurement bands (see Fig. S5(a)), close to the value of approximately 1.50 reported for annealed PP near room temperature [35]. Assuming isotropic free thermal expansion and a temperature-independent effective molecular polarizability, the Clausius-Mossotti relation [36] gives $(1/n)(\mathrm{d}n/\mathrm{d}T) = -\alpha_{\mathrm{T}}(\varepsilon_{\mathrm{r}}-1)(\varepsilon_{\mathrm{r}}+2)/(2\varepsilon_{\mathrm{r}})$. Here $n$ is the PP refractive index, $T$ is the temperature, and $\varepsilon_{\mathrm{r}} = n^2$ is the relative permittivity. With the expansion coefficient of the thermomechanical model, this corresponds to $\mathrm{d}n/\mathrm{d}T \approx -2.2 \times 10^{-4}\ \mathrm{K}^{-1}$. The refractive index at 220 GHz thus decreases from 1.4785 to 1.4715 between 25 and 57.4 $^{\mathrm{o}}$C. This estimate neglects temperature-induced changes in crystallinity and the photoelastic effect. Its uncertainty is assessed in Section III-C. For the absorption, we scaled the bulk power absorption coefficient reported at 300 K [35] with the relative temperature dependence reported in Ref. [15]. At 220 GHz, the estimated coefficient, $\alpha_{\mathrm{p}}$, increases from approximately 3.50 to 3.81 $\mathrm{m}^{-1}$ (+9%) over the same interval (see Fig. S5(b)).

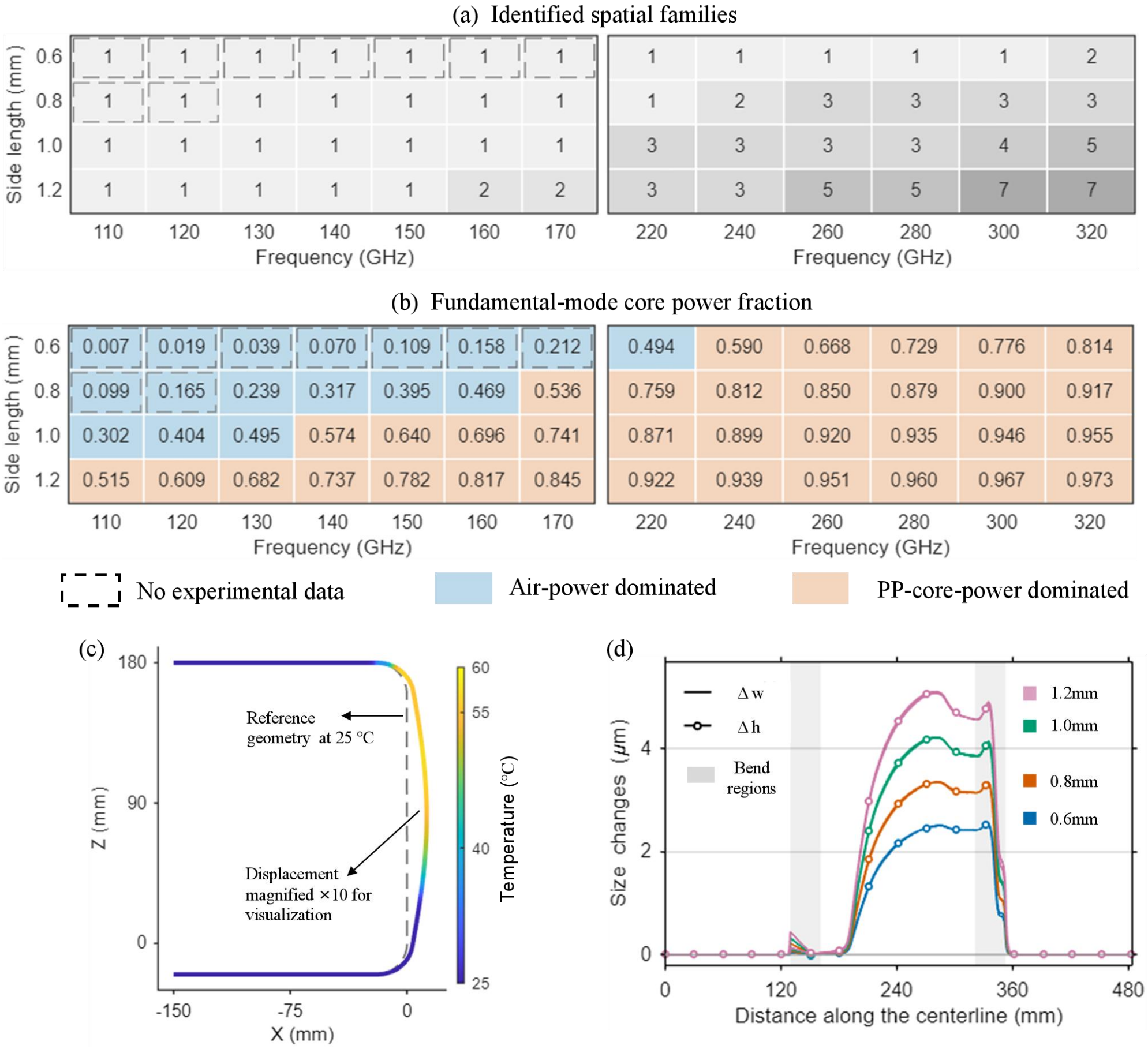

Fig. 2. Modal characteristics at 25 °C and calculated thermomechanical response after 180 s of localized heating. (a) Number of identified spatial mode families. (b) Fundamental-mode core power fraction; blue and orange cells denote air-dominant ($\Gamma_p<0.5$) and core-dominant ($\Gamma_p>0.5$) conditions, and dashed outlines mark conditions without experimental data. (c) Temperature distribution along the deformed centerline of the waveguide with a nominal side length of 1.0 mm; the displacement is magnified ×10 for visualization, and the dashed line shows the reference geometry at 25 °C. (d) Changes in cross-sectional width ($\Delta w$, lines) and height ($\Delta h$, circles) along the centerline for the four sizes; shaded bands mark the bends.

## *3.2 Measured Power Response*

The same three samples of each size were measured at all frequencies. For each sample-frequency combination, $P_1$ denotes the median received power (in dBm) over the reference interval, the first 5 s of each record, at 25 °C before heating. The median over the final 10 s of heating is denoted $P_2$. The received-power change is $\Delta P_{rec}=P_2-P_1$, expressed in decibels.

Figure 3 shows $\Delta P_{rec}$ for the four sizes. The fundamental mode is weakly confined for the 0.6-mm waveguides over 110-170 GHz and the 0.8-mm waveguides at 110 and 120 GHz (Fig. 2(b)). There, the received power did not exceed the noise floor, and these conditions were excluded. This leaves 43 of the 52 size-frequency combinations (hereafter, conditions) and 129 sample records. In three of these records, the heated-state power reached or approached the noise floor. The changes of sample 1 of the 1.0-mm waveguides at 280 and 300 GHz (-11.8 and -8.0 dB; Table S3) are noise-limited and represent decreases of at least about 7 and 5 dB, respectively. For sample 2 of the 1.2-mm waveguides at 320 GHz (-7.9 dB), the heated-state power remained marginally above the floor. These records are retained, because the rank-based statistics used below are insensitive to their exact values. For the weakest retained conditions (0.8 mm at 130 GHz and 1.2 mm at 170 GHz), the reference power lies only a few decibels above the floor. Their responses therefore carry a correspondingly larger uncertainty.

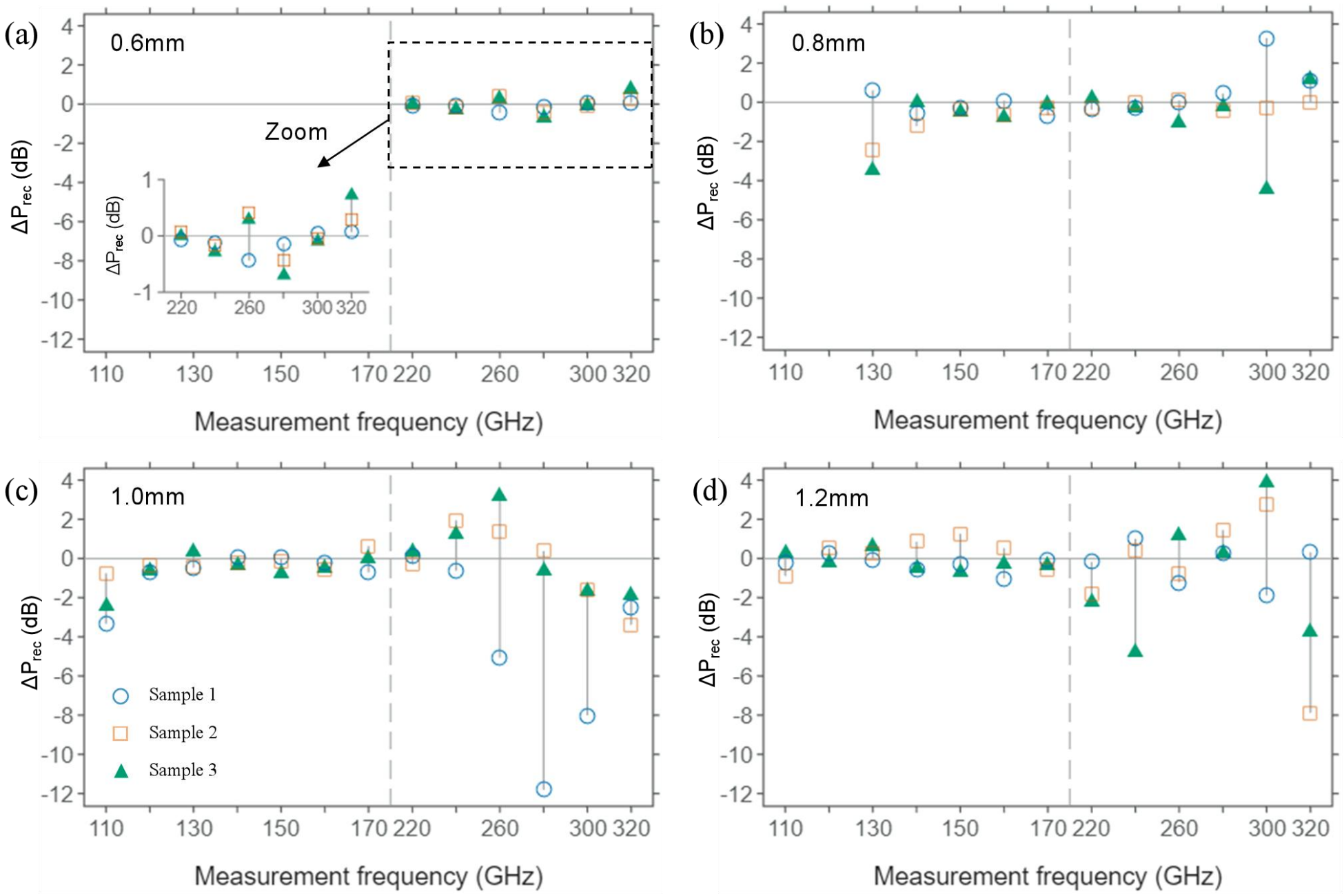

Fig. 3. Measured received-power changes at the end of localized heating for waveguides with nominal side lengths of (a) 0.6 mm, (b) 0.8 mm, (c) 1.0 mm, and (d) 1.2 mm. Blue open circles, orange open squares, and green filled triangles denote samples 1, 2, and 3 of each size. Gray vertical lines span the range of the three samples at each frequency; vertical dashed lines separate the 110-170 GHz and 220-320 GHz bands. Inset in (a): expanded vertical scale.

In the 110-170 GHz band, most responses are close to zero. All responses over 140-170 GHz lie within ±1.5 dB, and larger decreases occur only near the lower band edge (down to -3.45 dB for the 0.8-mm waveguides at 130 GHz). Differences among sizes become more pronounced in the 220-320 GHz band. The 0.6-mm responses remain within ±0.73 dB but vary in sign (inset of Fig. 3(a)). By contrast, the 0.8-mm responses span -4.45 to +3.28 dB at 300 GHz, and the three 1.0-mm responses at 260 GHz are approximately -5.1, +1.5, and +3.2 dB. For the 1.2-mm waveguides, all three samples reverse sign between 300 and 320 GHz, and +3.9 dB is the largest increase observed. Large positive and negative changes are not consistently associated with a particular sample and therefore cannot be attributed to a fixed sample property.

To relate the responses to the reference guided-wave states, we classified the 43 conditions into three groups using Figs. 2(a) and (b). The groups are multiple spatial families, a single family with the fundamental-mode power predominantly in the PP core, and a single family with the power predominantly in air. For each condition, the typical absolute response $M$ is the median of the absolute responses of the three samples. The response range $R$ is the difference between their maximum and minimum signed responses. Table II summarizes both metrics by their group medians and interquartile intervals [$Q_1$, $Q_3$], calculated over equally weighted conditions.

The The multiple-family group has the largest group medians of both $M$ and $R$ and the widest interquartile intervals. Its median $M$ is 1.067 dB, compared with 0.297 and 0.579 dB for the core- and air-dominant single-family groups. Its median $R$ is 2.62 and 2.18 times those of the two single-family groups and exceeds the upper quartiles of both (Table II). The ordering of the group medians of $R$ is unchanged when the three conditions within ±0.02 of the $\Gamma_p = 0.5$ threshold are reassigned or excluded. The smaller magnitudes of the single-family groups do not imply more consistent signs. Both positive and negative responses occur in 73.3% of the core-dominant conditions, compared with 65% of the multiple-family and 50% of the air-dominant conditions. Negative responses account for 20 of the 24 air-dominant records. With three samples per condition, these statistics describe the present data set rather than population parameters.

**Table 2. Received-Power Responses across Three Reference Guided-Wave Groups**

| Guided-wave group | Conditions/ records | Typical absolute response, $M$ (dB) | Response range across samples, $R$ (dB) | Positive/ Negative records | Conditions with both response signs |
| --- | --- | --- | --- | --- | --- |
| Multiple families | 20/60 | 1.067 [0.349, 1.979] | 1.796 [1.059, 5.966] | 25/35 | 13/20 (65%) |
| Single family<br>Power mainly in the PP core | 15/45 | 0.297 [0.217, 0.459] | 0.686 [0.482, 1.021] | 14/31 | 11/15 (73.3%) |
| Single family<br>Power mainly in air | 8/24 | 0.579 [0.411, 1.090] | 0.822 [0.273, 1.531] | 4/20 | 4/8 (50%) |

Table note: Group classification is based on the spatial mode families and fundamental-mode power distributions at the 25 $^{o}$C reference temperature.

Figure 4 shows how the responses develop in time for the same three 0.8-mm waveguides at 160, 220, and 300 GHz. These frequencies represent the air-dominant single-family, core-dominant single-family, and multiple-family states, respectively. In the two single-family cases (Figs. 4(a) and (b)), the changes remain within ±1 dB. The traces develop stable offsets of different sign and magnitude over the first tens of seconds of heating and recover to near their reference levels during cooling. In Fig. 4(a), the changes within the first seconds after the plates are inserted do not exceed 0.2 dB. The static presence of the plates therefore contributes little to the end-of-heating response in these records (see Section S8 in the Supplementary).

The 300-GHz case, where three spatial families (six polarization-resolved members) are guided, exhibits substantially greater variation (Fig. 4(c)). Sample 1 rises to a plateau of approximately +3.3 dB, sample 2 settles at a small negative offset, and sample 3 drops to between approximately -5 and -4 dB. Brief excursions occur near the start of heating and again near the start of cooling, for example a dip to approximately -0.8 dB for sample 2 at both transitions. Such mirrored, non-monotonic excursions are expected when an interference phase sweeps through an extremum during the fastest part of the temperature change, in opposite directions during heating and cooling. A monotonic change in attenuation would not produce them. The offset of approximately +0.4 dB that sample 3 retains at the end of the record may reflect slowly cooling surroundings or a small irreversible change in the sample.

Thermally induced changes in material properties and geometry affect both attenuation and phase, but the attenuation contribution is small. In the smooth-waveguide reference (Fig. S4), the calculated power changes remain below 0.3 dB in magnitude when the propagation phases are held at their reference values. The change in modal absorption is approximately $(\partial n_{\mathrm{eff}}/\partial n)\Delta\alpha_{\mathrm{p}}$ integrated over the heated length. Here $\partial n_{\mathrm{eff}}/\partial n$ is the sensitivity of the effective index to the core index, and $\Delta\alpha_{\mathrm{p}}$ is the change in bulk power absorption. The resulting power change amounts to -0.14 dB for the 0.8-mm waveguide at 220 GHz (see Section S3 in the Supplementary). End-face reflections and the perturbation of the guided modes by the heating plates are likewise estimated to be negligible (Section S8). By contrast, the accumulated propagation phases change by tenths of a radian to more than 2 rad, and by different amounts for different modal members (Section 3). With coupling along the waveguide, these changes alter the energy exchange between members and the overlap of the output field with the receiving field [45]. Phase changes of order 1 rad can shift the interference substantially toward constructive or destructive, enough to produce the large responses of either sign in Fig. 3.

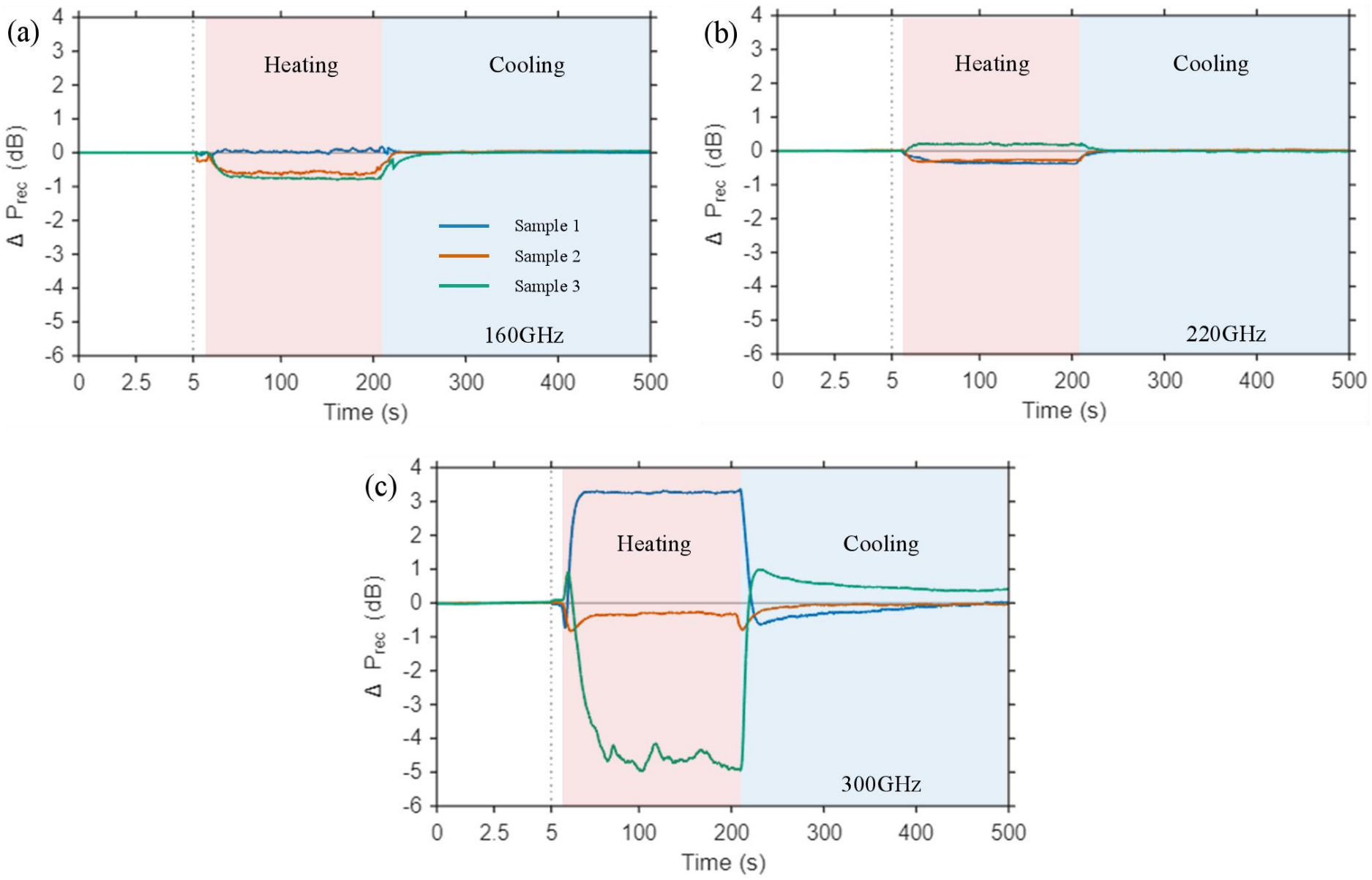

Fig. 4. Measured received-power changes during localized heating and subsequent cooling for the same three waveguides with a nominal side length of 0.8 mm at (a) 160 GHz (single family, power mainly in air), (b) 220 GHz (single family, power mainly in the core), and (c) 300 GHz (three spatial families). Each trace is referenced to its median power over the first 5 s. Time is measured from the first recorded power reading; the first 5 s, which show the room-temperature baseline, are plotted on an expanded scale. The shaded regions indicate the heating and cooling periods, whose boundaries are known to within approximately ±1 s (Section 2).

### *3.3 Multiple-Family Regime*

For the multiple-family conditions, we model coherent guided-mode propagation with coupled-mode theory [40,45]. The model retains all polarization-resolved members, takes the local propagation parameters from the material and geometric perturbations of Section 3.1, and accumulates the phase along the centerline of each state. The accumulated propagation phase of member $m$ is

$$\Phi_m^{(q)} = \int_0^{L^{(q)}} \beta_m^{(q)}(\ell)\, d\ell \ , \ q \in \{r, h\} \tag{2}$$

where $q=r$ and $q=h$ denote the reference (25 °C) and heated states, and $\ell$ is the arc length along the centerline in each state. The total centerline length is $L^{(q)}$, and $\beta_\mathrm{m}^{(q)}$ is the phase constant of member $m$. Changes in material properties and cross-sectional dimensions enter through $\beta_\mathrm{m}^{(q)}$, whereas the thermal elongation enters through the integration path [46].

To first order in the temperature rise $\Delta T$, the phase change of Eq. (2) can be written in closed form (Section S5). Let $s$ be the arc length in the reference state, which labels material positions along the guide. Under isotropic free thermal expansion with coefficient $\alpha_\mathrm{T}$, a heated segment is a uniformly scaled copy of the reference segment. By the scaling property of Maxwell’s equations, scaling all dimensions of a nondispersive structure by $(1+\alpha_\mathrm{T}\Delta T)$ changes the accumulated phase by the same amount as raising the frequency by that factor. This change is $k_0 n_{g,m}\alpha_\mathrm{T}\Delta T$ per unit length, where $k_0$ is the free-space wavenumber and $n_{g,m}$ is the group index of member $m$. Adding the thermo-optic contribution gives

$$\Delta\Phi_m \equiv \Phi_m^{(\mathrm{h})} - \Phi_m^{(\mathrm{r})} \simeq k_0 \int_0^{L^{(\mathrm{r})}} \left[ n_{\mathrm{g},m}\, \alpha_\mathrm{T} + \frac{\partial n_{\mathrm{eff},m}}{\partial n} \frac{dn}{dT} \right] \Delta T(s)\, ds \ , \ \frac{\partial n_{\mathrm{eff},m}}{\partial n} = \frac{n_{\mathrm{g},m}\, \Gamma_{\mathrm{E},m}}{n} \tag{3}$$

where $n_{eff,m}$ is the effective index and $\Gamma_{E,m}$ is the fraction of the electric energy of member $m$ stored in the core. The second relation follows from the variational expression for $\beta_m$ and the equality of the time-averaged electric and magnetic energies of a guided mode [46]. When $(\mathrm{d}n/\mathrm{d}T)/\alpha_{\mathrm{T}}$ is uniform along the guide, Eq. (3) reduces to

$$\Delta\Phi_m \simeq k_0 \, n_{\mathrm{g},m} \, \Delta L_{\mathrm{th}} \left(1-\frac{\Gamma_{\mathrm{E},m}}{\Gamma_{\mathrm{E}}^{*}}\right), \Gamma_{\mathrm{E}}^{*} \equiv -\frac{n\,\alpha_{\mathrm{T}}}{dn/dT} \tag{4}$$

where $\Delta L_{\mathrm{th}} = \alpha_T \int \Delta T \mathrm{d}s$ is the free thermal elongation of the centerline. Equation (4) separates the two competing effects. Thermal expansion lengthens the optical path of the whole mode in proportion to its group index. The thermo-optic decrease of the PP index, by contrast, acts only on the electric energy in the core. The two contributions cancel at the critical core electric-energy fraction $\Gamma_{\mathrm{E}}^{*}$, which for the Clausius-Mossotti estimate equals $2\varepsilon_{\mathrm{r}}/[(\varepsilon_{\mathrm{r}}-1)(\varepsilon_{\mathrm{r}}+2)]$ to first order. Evaluated with the mean thermo-optic and expansion coefficients over 25-57.4 $^{\mathrm{o}}$C, $\Gamma_{\mathrm{E}}^{*}$ = 0.86-0.89 for PP over 110-320 GHz (Section S5). Members with $\Gamma_{\mathrm{E,m}} > \Gamma_{\mathrm{E}}^{*}$ acquire negative phase shifts, whereas less-confined members acquire positive shifts that grow as their confinement decreases.

For the 0.8-mm waveguide at 300 GHz, the two fundamental members ($\Gamma_{\mathrm{E}} = 0.911$) lie just above $\Gamma_{\mathrm{E}}^{*}$. Thermal expansion contributes +5.34 rad and the thermo-optic effect -5.49 rad, leaving -0.15 rad. By contrast, the four higher-order members ($\Gamma_{\mathrm{E}}$ = 0.50-0.80) acquire +0.55 to +2.22 rad (Table S2). Numerical integration of Eq. (2) along the deformed, smooth guide reproduces all six values within 0.03 rad (Fig. 5(a)). Because the fundamental-mode shift results from a near cancellation, its value is sensitive to the uncertainty of $\mathrm{d}n/\mathrm{d}T$. A ±20% change in $\mathrm{d}n/\mathrm{d}T$ moves it between +0.95 and -1.25 rad. The phase differences between the fundamental and higher-order members, 0.70-2.37 rad for the nominal coefficient, are robust and remain between 0.58 and 2.91 rad (Table S2). For the same thermal elongation and confinement, the phase shifts scale with $k_0$, so the same heating produces proportionally larger phase changes at higher frequencies.

The model also includes the surface variations introduced by FDM printing, which make the waveguide nonuniform along its length. The surface statistics of the present samples were not measured. We assumed a root-mean-square (RMS) roughness of 20 μm, the lower end of the 20-25 μm range reported for FDM-printed cores [28]. The longitudinal correlation length was set to $L_{\mathrm{c}}$ = 1 mm, equivalent to 2.5 nozzle diameters. The normal displacements of the four longitudinal faces were modeled as independent random profiles with normalized autocorrelation $\rho(\Delta s_0)=exp(-|\Delta s_0|/L_c)$, where $\Delta s_0$ is the longitudinal separation in the reference state. With this correlation length, $|\beta_m-\beta_n|L_{\mathrm{c}} \approx$ 1.3-1.8 between the fundamental and higher-order members at 0.8 mm and 300 GHz, so the roughness spectrum retains appreciable power at the intermodal phase mismatches. We generated 150 roughness realizations, each used for both the reference and the heated calculation. The complex modal amplitudes evolve as [40]

$$\frac{da^{(q)}(\ell)}{d\ell} = \left[ iB^{(q)}(\ell) + iC^{(q)}(\ell) - \frac{1}{2}A^{(q)}(\ell) \right] a^{(q)}(\ell) \tag{5}$$

where $a^{(\mathrm{q})}$ is the column vector of modal amplitudes and the diagonal matrix $B^{(q)}$ contains the phase constants that produce the accumulation in Eq. (2). The matrix $C^{(q)}$ describes coupling between members and additional phase contributions arising from the nonuniformities along the waveguide. Its roughness term is obtained from the modal propagation constants and the overlaps between the transverse magnetic fields of the unperturbed and perturbed cross sections. Each face contributes in proportion to its local normal displacement. In the bends, $C^{(q)}$ also includes mode coupling to first order in the local centerline curvature. To separate the effects of thermal phase shifts from those of mode-dependent bend radiation, we neglect the latter in the baseline calculation. The diagonal matrix $A^{(q)}$ thus contains only the power attenuation coefficients for material absorption. Writing $a_m = c_m \exp(i\Phi_m)$ shows explicitly where the thermal phase enters:

$$\frac{dc_m}{dl} = i \sum_n C_{mn}(l)c_n(l) \exp[-i(\Phi_m(l) - \Phi_n(l))] - \frac{A_m(l)}{2} c_m(l) \tag{6}$$

The propagation phases act only through the relative phases $\Phi_m$-$\Phi_n$ inside the coupling terms and through the output phases in the coherent receive projection below. Without coupling and with reception dominated by a single member, the received power would be insensitive to the thermal phase.

We take the transverse $x$ axis to be perpendicular to the plane of the U-shaped waveguide, along the polarization direction of both horns. The horn aperture fields are idealized as spatially uniform and $x$-polarized. The input modal amplitudes and the receive projection follow from the overlap between this aperture field and the modal fields. Both are dominated by $\mathrm{E}_{11}{}^{x}$, but the propagation calculation retains all members and their mutual coupling, so that higher-order members contribute to the output field. The modeled received power and its thermally induced change are

$$p_{rec}^{(q)} = \left| \left[ b^{(q)} \right]^{\mathrm{H}} a^{(q)} \left( L^{(q)} \right) \right|^2, \ \Delta P_{rec} = 10 \log_{10} \left( \frac{p_{rec}^{(h)}}{p_{rec}^{(r)}} \right) \tag{7}$$

where $b^{(q)}$ is the receive-projection vector, which describes the spatial and polarization matching between each output member and the receiving field, and the superscript H denotes the conjugate transpose. The power $p_{\mathrm{rec}}{}^{(q)}$ is evaluated on a common amplitude scale in both states.

To isolate the contribution of the propagation phase, we compare three calculation cases (see Fig. 5(b)), defined in terms of the material coordinate $s$. The “Thermal” case includes all modeled thermal changes in propagation phase, attenuation, coupling, and the input and receive conditions. The “Phase” case allows only the accumulated propagation phases $\Phi_m(s)$ to take their heated-state values, while all other contributions, including the coupling, retain their reference values. The “Phase fixed” case holds $\Phi_m(s)$ at its reference-state value at every material position while retaining all other thermal effects. For each roughness realization, the three cases share the same reference state, enabling a paired comparison.

In Fig. 5(b), the $5^{\mathrm{th}}$-$95^{\mathrm{th}}$ percentile intervals of the Thermal and Phase cases are similar. Both span zero and extend to large positive and negative values, so substantial power increases and decreases persist when only the propagation phase is allowed to change. By contrast, the Phase-fixed interval is narrow and concentrated near zero. The measured responses of the three samples all lie within the Thermal and Phase intervals. The Phase-fixed interval does not encompass the larger changes.

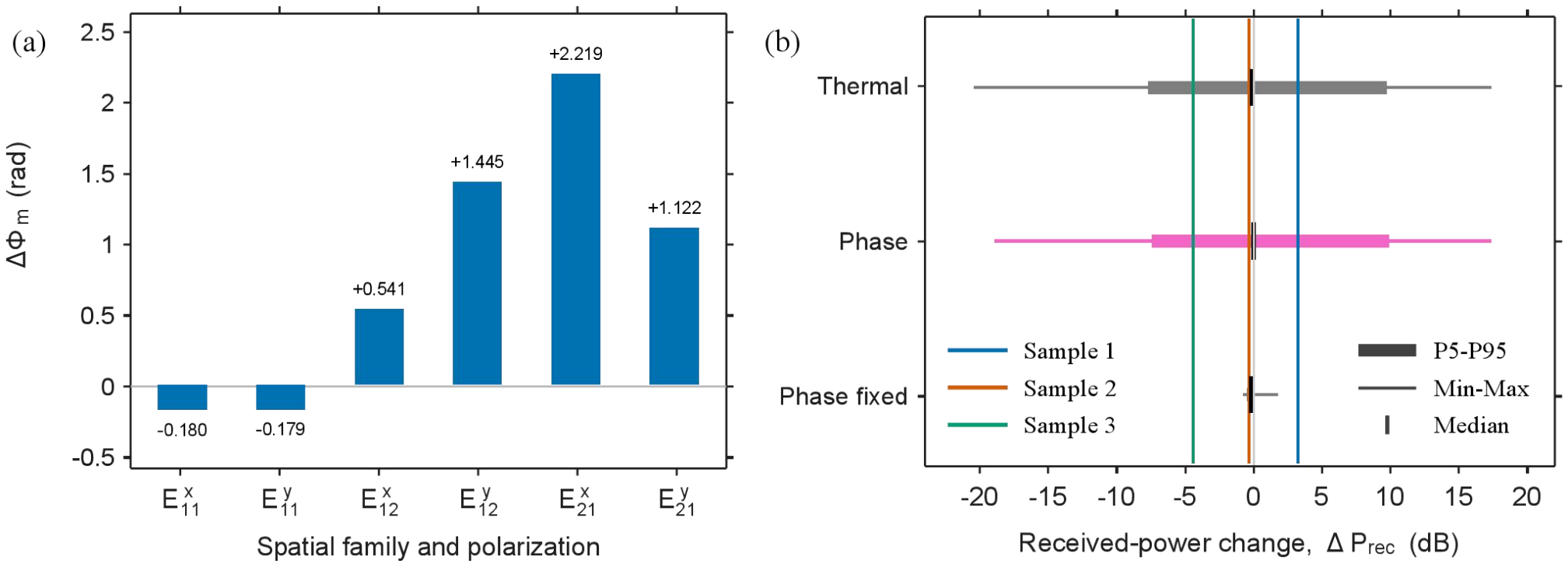

Fig. 5. Calculated phase and received-power responses of a waveguide with a nominal side length of 0.8 mm at 300 GHz. (a) Thermally induced phase changes of the six polarization-resolved members in the idealized smooth waveguide, obtained by integrating Eq. (2); Table S2 compares them with the closed-form estimate of Eq. (4). (b) Received-power responses for the Thermal, Phase, and Phase fixed cases across 150 roughness realizations: thin lines, full range;

thick bars, 5th-95th percentile intervals; black ticks, medians. Colored vertical lines indicate the measured responses of the three samples.

These results follow from the structure of Eq. (7). Heating changes the propagation phases of the fundamental and higher-order members by different amounts (Fig. 5(a)). This alters the modal amplitudes along the guide and at its output even when the coupling coefficients are unchanged. At the receiver, each interference cross term is proportional to the cosine of the relative phase, so the sign of the power change depends on the phase relationship before heating. Because different roughness realizations produce different mode-mixing patterns and reference phases, the same thermal perturbation can weaken destructive interference in one sample and strengthen it in another. The receiving horn, which feeds a single-mode metallic waveguide, thus acts as the mode-selective element that converts intermodal phase changes into power changes, as in modal noise in multimode fibers [38].

The three cases show the same behavior for all 20 multiple-family conditions (Table S3). The width of the Phase-case interval is 96.8%-102.4% of that of the Thermal case, whereas holding the phases fixed reduces the width to 2.1%-7.0%. The propagation phase alone therefore reproduces nearly the entire calculated response. The calculations are also consistent with the measurements. Of the 60 measured responses, 57 (95%) fall within the corresponding 5th-95th percentile intervals of the Thermal case. In some conditions, the measured spread is narrower than the calculated interval (1.5 dB versus 11.8 dB for 1.0 mm at 320 GHz). This is consistent with samples printed from the same toolpath sharing part of their nonuniformity, whereas the model treats them as independent realizations. The calculated intervals thus give a conservative estimate of the sample-to-sample spread. The agreement between the Thermal and Phase intervals also holds for all bend-loss levels tested (Section S10). Together, these comparisons consistently indicate that propagation-phase changes, acting through intermodal coupling and coherent reception, dominate the large responses in the multiple-family regime.

### *3.4 Single-Family Regime*

We then examine whether the guided-field model accounts for the single-family responses, using the 0.8-mm waveguide at 220 GHz (power mainly in the core) and 160 GHz (power mainly in air). The guided-field phase changes by 0.43 and 0.99 rad, respectively (Eq. (2), Table S2). However, the phase of a single dominant member does not affect its received power, so the calculations predict only slight decreases (Fig. 6). The measured responses take both signs and differ among samples, which suggests interference with a second coherent field.

A natural candidate is radiation that bypasses the waveguide. Some of the radiation that does not couple into the guided modes at the input (Section II) may reach the receiving horn after scattering from nearby objects. There it combines coherently with the guided output. We model this background as an external field of fixed amplitude and phase. It is formed by six components with Rayleigh-distributed magnitudes and uniformly distributed phases. The components are scaled so that the expected sum of their powers equals 1% or 10% of the guided power received before heating (Section S7). The complex amplitude of the guided contribution in the receive channel is

$$g^{(q)} = \left[ b^{(q)} \right]^{\mathrm{H}} a^{(q)} \left( L^{(q)} \right) \tag{8}$$

whose amplitude and phase account for the thermally induced changes in material properties, cross-sectional dimensions, and propagation path. Denoting the equivalent external-field amplitude in the same receive channel by $g_{ext}$, the received power becomes

$$p_{rec}^{(q)} = \left| g^{(q)} + g_{ext} \right|^2 = \left| g^{(q)} \right|^2 + \left| g_{ext} \right|^2 + 2 \left| g^{(q)} \right| \left| g_{ext} \right| \cos \theta^{(q)} \tag{9}$$

where $\theta^{(q)}$ is the relative phase between the guided and external contributions, and the last term is their interference cross term. The received-power change follows from the heated-to-reference ratio in Eq. (7) with the total powers of Eq. (9), and $g_{ext}$ is identical in both states of each paired comparison.

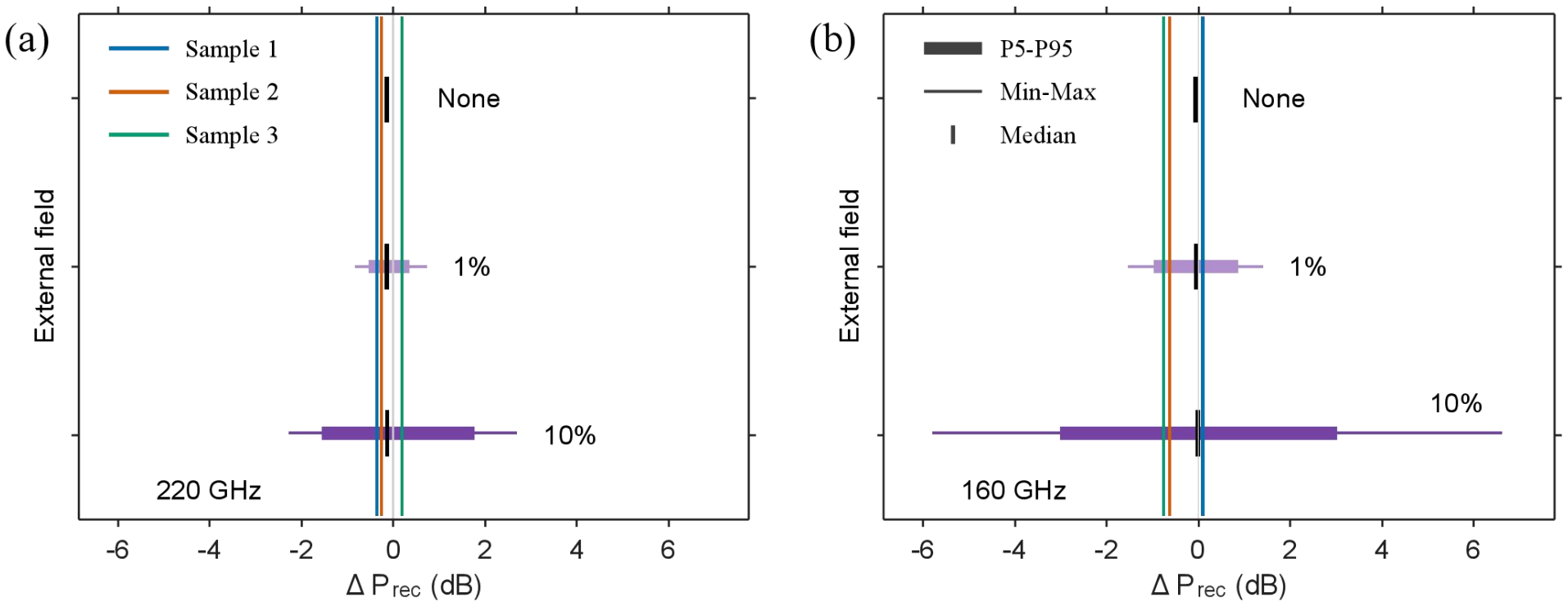

Fig. 6. Received-power responses of a waveguide with a nominal side length of 0.8 mm under single-family conditions: (a) 220 GHz, power mainly in the PP core; (b) 160 GHz, power mainly in air. In each panel, the rows correspond to no external field and to bypass-power ratios of 1% and 10%; bars and ticks are defined as in Fig. 5(b), and colored vertical lines indicate the measured responses of the three samples.

Adding a fixed external field broadens the calculated distributions at both frequencies from a narrow range near zero to intervals extending to both positive and negative values (Fig. 6). The intervals widen as the bypass ratio increases from 1% to 10% and are wider at 160 GHz than at 220 GHz. At both frequencies, the measured responses of all three samples lie within the $5^{th}$-$95^{th}$ percentile interval of the 1% calculation. These features follow from the interference term in Eq. (9). For a weak external field, $r = |g_{ext}|/|g^{(r)}| \ll 1$, expanding Eq. (9) gives

$$\left|\Delta P_{\mathrm{rec}} - \Delta P_{\mathrm{g}}\right| \lesssim \frac{40}{\ln 10}\, r \left|\sin\frac{\Delta\theta}{2}\right| \approx 17.4\, r \left|\sin\frac{\Delta\theta}{2}\right| \quad \mathrm{dB} \tag{10}$$

where $\Delta P_{\mathrm{g}}$ is the guided-field change and $\Delta\theta = \theta^{(h)} - \theta^{(r)}$. The response thus scales with the external-to-guided amplitude ratio and the sine of half the thermal phase change. Its sign is set by the phase relationship before heating, which differs among samples. For a 1% bypass ratio ($r = 0.1$), the bound is 0.83 dB at 160 GHz and 0.37 dB at 220 GHz, which explains the broader distributions at 160 GHz. Across the 23 single-family conditions, the thermal phase shift of the fundamental mode ranges from 0.19 to 1.31 rad (Table S4). Normalized by the temperature rise and the heated length, this range corresponds to 0.05-0.32 $\mathrm{rad \cdot K^{-1} \cdot m^{-1}}$. The shift decreases as the confinement approaches $\Gamma_{\mathrm{E}}^{*}$. Without an external field, the calculated received-power changes range from -0.208 to -0.029 dB. With an external field, the measured ranges lie within the 1% intervals for 13 of the 23 conditions and within the 10% intervals for 19 (Table S4).

The remaining four conditions show where further contributions enter. Two have the weakest confinement (0.8 mm at 130 GHz and 1.0 mm at 110 GHz). The other two lie close to the onset of the second family (1.2 mm at 140 and 150 GHz), where higher-order members may join the interference. In the air-dominant group, 20 of the 24 responses are negative, a predominance that the interference model, which has no preferred sign, does not reproduce. Bend radiation does not explain it either, because the estimated bend loss of the fundamental mode decreases on heating in all eight conditions (Section S10). The heating plates, however, may alter the external field by reflecting or blocking radiation (Section S8). Thus, a single, well-confined mode family operated away from the onset of the next family should minimize the thermal response.

### *3.5 QPSK Transmission*

To demonstrate data transmission over the waveguide link under localized heating, we transmitted a 1-GBd QPSK signal through one of the 1.0-mm waveguides used in the CW measurements. The EVM and the constellations were compared before and during heating. The carrier frequency of 100 GHz was set by the available communication setup. This frequency lies below the CW measurement bands, so the test serves as a demonstration of data transmission and is not compared quantitatively with the CW results. At 100 GHz, the waveguide supports only the fundamental family (calculated $\Gamma_p \approx 0.20$; Section S9). In the setup of Fig. 7(a), a Tektronix AWG70002A arbitrary waveform generator produced the QPSK waveform (roll-off factor 0.35, occupied bandwidth 1.35 GHz) at an intermediate frequency (IF) of 4 GHz. An Eravant SFU-10 balanced upconverter mixed it with a 96-GHz local-oscillator signal to produce the upper sideband centered at 100 GHz. The local-oscillator signals of the transmitter and receiver were supplied by two active frequency triplers (TMAM-075110-0312-10) driven by a common SLFS4400 signal generator. Following amplification by 30 dB (TMLA-075110-3050-10), the signal was coupled into the waveguide through an HA10-20 standard-gain horn, and an identical horn collected the waveguide output. As in the CW measurements, both horns were polarized perpendicular to the plane of the U-shaped waveguide. The received signal was amplified by a low-noise amplifier and downconverted to the IF using an Eravant SFD-10 downconverter. An STW-FSJ1-RC reference module provided a common clock reference for the instruments.

The heating plates and the temperature monitoring were the same as in Section II. The local air temperature was 30-31 $^{\mathrm{o}}$C before heating. It was then raised to 56-58 $^{\mathrm{o}}$C and maintained within this range for at least 8 min. Before heating and again during this plateau, the received IF waveforms were recorded at seven power settings of the transmit front end, from -8 to -2 dBm in 1-dB steps. They were analyzed using Tektronix software to obtain the RMS EVM and the constellations. At each setting, the RMS EVM was lower during heating than before heating (Fig. 7(b)). At -7 dBm, for example, it decreased from approximately 21.8% to 18.4%. The four constellation clusters remained well separated in both cases (insets of Fig. 7(b)). These results demonstrate QPSK transmission at a gross bit rate of 2 Gbit/s over the waveguide link during localized heating, with no loss of signal quality.

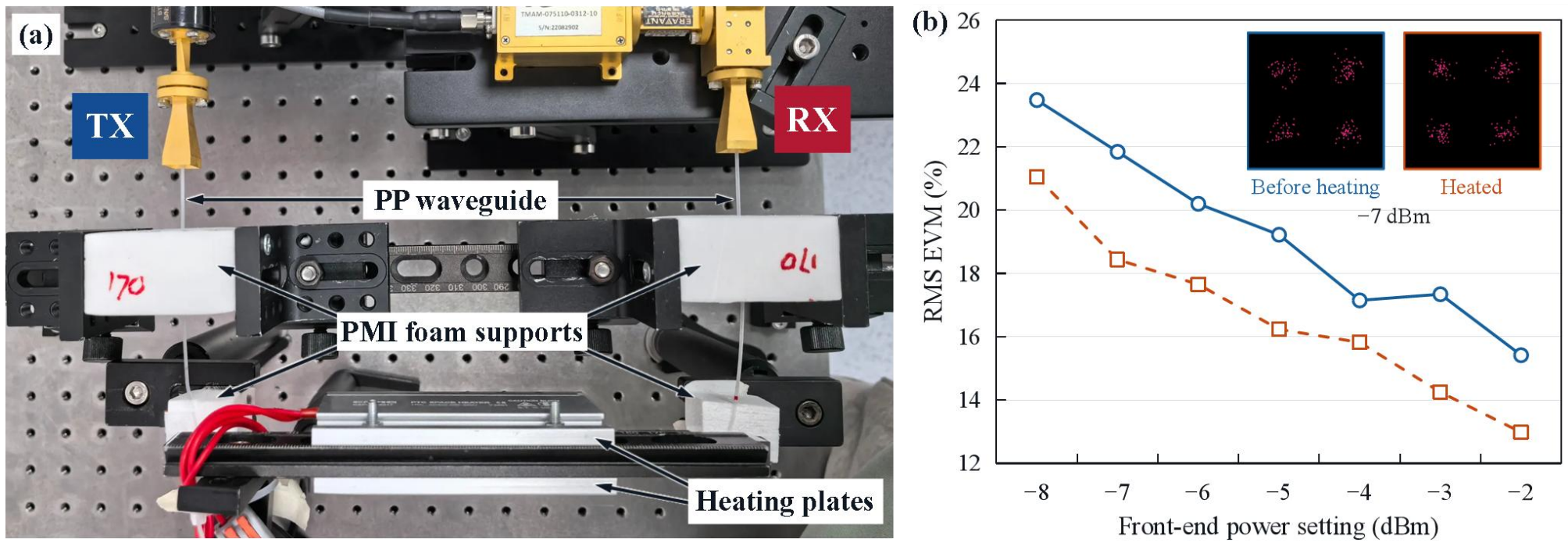

Fig. 7. Transmission of a 1-GBd QPSK signal at 100 GHz through a PP waveguide with a nominal side length of 1.0 mm before and during localized heating. (a) Photograph of the experimental setup. (b) RMS EVM as a function of the power setting of the transmit front end. The insets show the received constellations at -7 dBm before heating (left) and during heating (right).

## 4. Conclusion

We measured the received power of 3D-printed, air-clad polypropylene waveguides of four cross-sectional sizes at 110-320 GHz during localized heating and cooling. We also tested 1-GBd QPSK transmission. We analyzed the power responses with thermomechanical, modal, and coupled-mode calculations and derived a closed-form expression for the thermal phase shift of a guided mode. A local temperature rise of about 32 K changed the received power by up to several decibels. The changes were largely reversible, often differed in sign among nominally identical samples, and were largest when several mode families were guided. Heating changes the modal attenuation only slightly but shifts the modal phases, by more than 2 rad for some modes. Because thermal expansion and the thermo-optic effect nearly cancel for well-confined modes, modes of different confinement acquire different phase shifts.

Interference converts these phase shifts into power changes. With several mode families, the unequal shifts alter the intermodal interference and account for nearly the entire calculated response. With a single family, the guided field alone changes very little, and its interference with weak radiation that bypasses the waveguide can account for most of the responses. In both regimes, the interference state before heating sets the sign of the response, so thermal stability depends on the coherence of the entire link. A single, well-confined mode family and suppressed bypass radiation should reduce the thermal response. The calculated phase sensitivity of 0.05-0.32 $rad·K^{-1}·m^{-1}$ of heated waveguide offers a route to temperature sensing. The QPSK test demonstrated data transmission at a gross bit rate of 2 Gbit/s over the heated waveguide link, with no increase in EVM. Future work will extend the data transmission tests to higher frequencies with well-confined modes and will develop phase-based temperature sensing.

**Funding.** Natural Science Foundation of Hebei Province (F2026105021); National Natural Science Foundation of China (62471033, W2621063).

**Disclosures.** The authors declare no conflicts of interest.

**Data availability.** Data underlying the results presented can be obtained from the corresponding author upon request.

**Supplemental document.** See Supplement 1 for supporting content.